\documentclass[%
 reprint,
 superscriptaddress,
 amsmath,amssymb,
 aps,
 prb,
]{revtex4-2}

\usepackage{graphicx}
\usepackage{dcolumn}
\usepackage{bm}
\usepackage{siunitx} 
\usepackage[noabbrev]{cleveref} 
\usepackage{epstopdf}

\begin{document}


\title{Performance Cost of Lateral Disorder in Photovoltaic Devices}

\author{Caden S. Kennedy}
 \affiliation{Department of Physics and Astronomy, Bowling Green State University, Bowling Green, Ohio 43403, USA}

\author{Tiyinoluwa O. Olushola-Alao}
 \affiliation{Department of Physics and Astronomy, Bowling Green State University, Bowling Green, Ohio 43403, USA}

\author{Samuel C. Huber}
 \affiliation{Department of Physics and Astronomy, Bowling Green State University, Bowling Green, Ohio 43403, USA}

 \author{Eric Colegrove}
\affiliation{National Laboratory of the Rockies, 15013 Denver West Pkwy, Golden, Colorado 80401, USA}

\author{Matthew O. Reese}
\affiliation{National Laboratory of the Rockies, 15013 Denver West Pkwy, Golden, Colorado 80401, USA}

\author{Marco Nardone}
 \email{marcon@bgsu.edu}
 \affiliation{Department of Physics and Astronomy, Bowling Green State University, Bowling Green, Ohio 43403, USA}
 
\date{\today}

\begin{abstract}
Spatial disorder is ubiquitous in photovoltaic devices, yet its impact on macroscopic performance is difficult to predict because local photodiodes are electrically coupled and respond exponentially to voltage. Here, we develop a general analytical and numerical framework that quantifies the performance cost of lateral disorder. In the equipotential regime, we show that the open-circuit voltage penalty has an exact statistical form governed by the cumulant generating function of the local photovoltage distribution. This result establishes a universal disorder penalty and identifies a dimensionless disorder strength that determines the importance of distribution shape. Weak disorder is governed primarily by variance, whereas stronger disorder becomes increasingly sensitive to skewness, higher-order statistics, and low-voltage tails. Finite element simulations of spatially coupled photodiodes validate the analytical predictions and connect the theory to variations in carrier lifetime, doping, and band gap. Application to experimentally measured doping distributions demonstrates how spatially resolved characterization can be translated into device-level voltage and efficiency losses. Beyond photovoltaics, the framework illustrates how disorder in strongly coupled networks of exponentially responding elements can produce an emergent response that differs systematically from the average local behavior.
\end{abstract}

\maketitle


\section{\label{sec:intro}Introduction}

Spatial variations in material and electronic properties are intrinsic to many photovoltaic (PV) devices. Such disorder is especially pronounced in polycrystalline absorbers, where variations in composition, grain structure, defects, grain boundaries, and interfaces produce local variations in electronic properties over a wide range of length scales. However, spatial electronic disorder is not unique to thin-film PV and can occur across PV material systems and device architectures.

Advances in spatially resolved characterization have increasingly made disorder experimentally quantifiable. Correlative microscopy and spectroscopy can now relate local microstructure to optoelectronic response at or below the grain scale in polycrystalline devices \cite{kutesMappingPhotovoltaicPerformance2016, tennysonHeterogeneityMultipleLength2019a, dohertyPerformancelimitingNanoscaleTrap2020}. In copper indium gallium diselenide (CIGS), composition and band-gap fluctuations, grain-boundary potential variations, and spatially varying carrier lifetimes and diffusion lengths have been measured \cite{sadewasserSurfacePotentialChalcopyrite2006,wilksIntergrainVariationsChemical2012,peedleRoleNanoscaleCompositional2023,thomasEffectGaVariation2025}. Cd(Se,Te) devices similarly exhibit grain-scale variations in luminescence, recombination, transport, doping, and electrostatic potential associated with compositional variation, grain boundaries, and compensated doping \cite{moseleyLuminescenceMethodologyDetermine2018,xiaoDirectMicroscopyImaging2020,kuciauskasIdentificationRecombinationLosses2021,bowmanSpatiallyResolvedPhotoluminescence2024,jiangMicroelectronicStructureDoping2025}. Perovskite devices display substantial lateral variations in photovoltage and photocurrent associated with grain boundaries, interfaces, ion migration, and defect formation \cite{leblebici2016, yaoDependenceHeterogeneityGrain2022,buiSpatiallyResolvedPower2023,shiMicrohomogeneityLateralEnergy2024}. These measurements establish that spatial disorder is widespread, but a spatial map of a material or device property does not by itself reveal its effect on device performance.

Here we address the general question: how can an arbitrary spatial distribution of local PV properties be related to the performance of the complete device? The connection between local disorder and macroscopic performance is nontrivial because different regions of a PV device are electrically coupled via electrodes and the local current-voltage response is nonlinear. Because diode current depends exponentially on voltage, regions with different local properties contribute unequally to the terminal response. Consequently, device performance generally cannot be inferred from the spatially averaged value of the underlying material property. Early theoretical treatments studied laterally nonuniform PV devices using the physics of random diode arrays coupled through resistive electrodes \cite{karpovEffectsNonuniformityThinfilm2002,karpovRandomDiodeArrays2004,shvydkaPowerGenerationRandom2005,grabitzModelingSpatiallyInhomogeneous2005, kanevceImpactNonuniformitiesThin2007}. Other analyses considered voltage losses associated with lateral band gap variations \cite{rauRadiativeEfficiencyLimits2004}.

In this work, we develop a general statistical and numerical framework for quantifying the effects of lateral disorder on integral PV device performance. We use spatial variations in local open-circuit voltage ($V_\mathrm{oc}$) as a canonical representation of electrical disorder and show that disorder produces an intrinsic voltage penalty arising from the exponential diode response. For an arbitrary probability distribution, this penalty is described exactly by the cumulant generating function of the local $V_\mathrm{oc}$ distribution. The resulting expansion identifies a dimensionless disorder strength metric and systematically relates the macroscopic voltage loss to the variance, skewness, and higher-order statistical properties of the disorder. In the weak-disorder limit, the response is governed primarily by low-order statistics, whereas stronger disorder becomes increasingly sensitive to higher moments and distribution tails. Finite-element simulations of spatially coupled photodiodes are used to test the analytical predictions and to examine the role of distribution shape and spatial organization. The framework is then connected to physical disorder in quantities such as carrier lifetime, doping, and band gap. Although $V_\mathrm{oc}$ provides the most direct analytical measure of this statistical cost, the resulting voltage loss also propagates to fill factor and conversion efficiency. The approach therefore provides a general means of connecting spatially resolved measurements of disorder to PV device-level performance.

This paper is organized as follows. Sec. \ref{sec:theory} describes the analytical theory underlying the statistical framework and the numerical approach to cell-scale device simulation with lateral disorder. In Sec. \ref{sec:results}, distinct distribution classes are compared in terms of device performance effects. The effects of doping nonuniformity based on experimental data are also presented. Limitations and extensions of the theory are discussed in Sec. \ref{sec:disc}. Sec. \ref{sec:conc} summarizes the conclusions. 

\section{\label{sec:theory}Theory and Methods}

\begin{figure}[htb]
\centering
    \includegraphics[width=0.8\columnwidth]{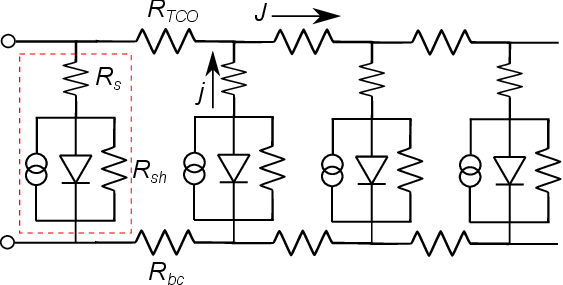}
\caption{\label{fig:circuit} Equivalent circuit of a solar cell as a photodiode array with series, $R_s$, shunt, $R_{sh}$, back contact, $R_{bc}$, and transparent conductive oxide, $R_{TCO}$, resistances. A unit cell with local diode current density, $j$, is shown by the red, dashed square. All micro-diodes have individual properties and contribute to lateral current density, $J$. This sketch is a 1D network of unit cells, but the numerical models are 2D.}
\end{figure}

The model system is based on a random diode array in which a large-area device is represented by elemental photodiodes connected in parallel via top and bottom electrodes \cite{karpovRandomDiodeArrays2004}. A schematic is shown in Fig. \ref{fig:circuit} where each photodiode at position $\mathbf{r}$ supplies a current density, $j(\mathbf{r})$, to the electrodes for a collective lateral current, $\mathbf{J}(\mathbf{r})$. Thin-film devices typically employ a transparent conductive oxide (TCO) front contact to permit light penetration and an opaque metal as the back contact. Here we assume the sheet resistance of the back contact, $R_{bc}$, is negligible compared to that of the TCO, $R_{TCO}$. 

For an electrostatic potential field, $V$, in the TCO layer, Ohm's law states that $\mathbf{J}=-\sigma\mathbf{\nabla}V$, where the conductivity can be obtained from the TCO sheet resistance ($R_{\square}$, units of $\Omega/\square$) $\sigma=1/(R_{\square}d)$. Current continuity requires $\nabla\cdot\mathbf{J}=Q$, where $Q=j/d$ is the current that enters per unit volume of electrode of thickness $d$. Taken together,
\begin{equation}
    \mathbf{\nabla}\cdot(-\sigma\mathbf{\nabla}V)=j/d
    \label{eq:diff}
\end{equation}
governs the behavior of the integral device \cite{nardone2020}. Current-voltage ($JV$) characteristics can be determined by specifying the voltage at a terminal and integrating the current over that terminal. The differential form of Eq. (\ref{eq:diff}) enables efficient computation using the finite element method (FEM). COMSOL Multiphysics$^\circledR$ was employed in this work for numerical simulation of a square cell with variable side length. FEM also permits arbitrary cell shapes, distributions of photodiode properties, light bias, and nonuniform contact conductivity. Mesh elements can be as small as desired, but here they were assumed to be similar to a polycrystalline grain size of 3 $\mathrm{\mu}$m. Though not specified here, series and shunt resistance can be included at the elemental diode level. Although Fig. \ref{fig:circuit} illustrates a one-dimensional network for clarity, the numerical model represents a two-dimensional distribution of local photodiodes coupled via the electrodes. The continuum formulation permits arbitrary lateral distributions of diode properties and electrode conductivity.

For the analytical development, we first consider an \textit{ideal} device with uncorrelated randomly distributed properties, no local series resistance, and infinite local shunt resistance. Correlations and resistances will be added in future work. For the ideal case, the local diode current density is, 
\begin{equation}
    j=j_0\left[\exp{\left(\frac{V}{AV_T}\right)}-1\right]-j_{ph},
    \label{eq:diode}
\end{equation}
where $j_0$ is the saturation current density, $A$ is the ideality factor, $j_{ph}$ is the photocurrent density, $V$ is the local voltage across the diode, and the thermal voltage is $V_T=kT/e$ where $k$ is Boltzmann's constant, $T$ is temperature, and $e$ is the elementary charge.

The integral (i.e., terminal) current density is obtained from the area average $J_{term}=\langle j \rangle$. In taking the area average of Eq. (\ref{eq:diode}), we will focus on saturation current disorder by assuming uniform $A=2$ (related to depletion region recombination) and $j_{ph}=30$ mA/cm$^2$. The local diode voltage, $V$, can also be considered uniform if the cell size, $L$, is smaller than the TCO screening length, $L_s\approx\sqrt{AV_T/(R_\square j_{ph})}$ \cite{karpovShuntScreeningSize2001} ($L_s\sim 5$ mm at room temperature and 1-sun light intensity). $L_s$ defines the characteristic lateral distance over which perturbations in diode current produce appreciable electrode potential variations.

In the $L\ll L_s$ equipotential regime, and with $A$ and $j_{ph}$ fixed, the total current density is determined by the area-average saturation current density, $\langle j_0\rangle$, in Eq. (\ref{eq:diode}). The terminal current is zero when the cell is at $V=V_{oc,term}$, even though individual local $j_0$ and $V_{oc}$ may vary. If $j_0[x(\mathbf{r})]$ depends on some spatially varying device property $x(\mathbf{r})$ then,
\begin{equation}
    V_{oc,term}=AV_T\left[\ln{(j_{ph})}-\ln{\langle j_0(x)\rangle}\right],
    \label{eq:vocterm}
\end{equation}
assuming $j_{ph}\gg j_0$. That is due to the sum of parallel currents, and it differs from the mean of local $V_{oc}$ values, 
\begin{equation}
    \langle V_{oc}\rangle=AV_T\left[\ln{(j_{ph})}-\langle\ln{j_0(x)}\rangle\right]. 
\label{eq:meanVoc}
\end{equation}
Defining voltage loss as $\Delta V_{oc}=\langle V_{oc}\rangle-V_{oc,term}$ yields,
\begin{equation}
     \Delta V_{oc}=AV_T\left[\ln{\langle j_0(x)\rangle}-\langle\ln{j_0(x)}\rangle\right]\ge 0.
    \label{eq:vocloss}
\end{equation}
The non-negativity of Eq. (\ref{eq:vocloss}) follows directly from Jensen's inequality, $\ln{\langle j_0(x)\rangle\ge\langle\ln{j_0(x)}\rangle}$, establishing that spatial variation in $j_0$ necessarily lowers the terminal voltage relative to the corresponding geometric-mean reference. The geometric mean, $j_{0,geo}=\exp{\langle \ln{j_0}\rangle}$, can be used to express Eq. (\ref{eq:vocloss}) as,
\begin{equation}
     \Delta V_{oc}=AV_T\ln{\left[\frac{\langle j_0(x)\rangle}{j_{0,geo}}\right]}.
    \label{eq:vocgeo}
\end{equation}

In cases where spatial $V_{oc}$ data is known, we use $j_0\approx j_{ph}\exp{\left(-V_{oc}/AV_T\right)}$ to obtain,
\begin{equation}
    \Delta V_{oc}=\langle V_{oc}\rangle+AV_T\ln{\left\langle \exp\left(\frac{-V_{oc}}{AV_T}\right)\right\rangle}.
    \label{eq:Deltavoc}
\end{equation}
Hence, $V_{oc}$ loss is determined by the area-averaged negative exponential of local $V_{oc}$. In fact, that term is the moment generating function $M_X(t)=\langle e^{tX}\rangle$, in the random variable $X$, with $X=V_{oc}$ and $t=-1/AV_T$. More directly related to Eq. (\ref{eq:Deltavoc}) is the cumulant generating function (CGF) $K(t)=\ln{\left [M_X(t)\right]}=\sum_{n=1}^{\infty}\kappa_nt^n/n!$, where $\kappa_n$ are the cumulants of the random variable. Cumulants are closely related to the moments such that the logarithmic term in Eq. (\ref{eq:Deltavoc}) can be written,
\begin{equation*}
    K(t)=-\frac{\langle V_{oc}\rangle}{AV_T}+\frac{\sigma^2}{2(AV_T)^2}-\frac{\gamma_1\sigma^3}{6(AV_T)^3}+\frac{\gamma_2\sigma^4}{24(AV_T)^4}-\dots
    \label{eq:loss}
\end{equation*}
where $\sigma^2$ is the $V_{oc}$ variance, $\gamma_1$ is the skewness, and $\gamma_2$ is the excess kurtosis. Defining a dimensionless disorder strength,
\begin{equation}
    \theta=\frac{\sigma}{AV_T},
    \label{eq:theta}
\end{equation}
provides the voltage loss expansion for any distribution,
\begin{equation}
    \frac{\Delta V_{oc}}{AV_T}=\frac{\theta^2}{2}-\frac{\gamma_1\theta^3}{6}+\frac{\gamma_2\theta^4}{24}\dots
    \label{eq:expansion}
\end{equation}
Therefore, the response is governed by two things, $\theta$ and the shape of the distribution defined by its cumulants. When $\theta\ll1$, disorder is weak and only lower order moments contribute to the loss. $\theta\approx 1$ implies that higher moments and tail structure start to become important. For strong disorder, $\theta\gg 1$, higher order moments can dominate and low-voltage tail states become increasingly impactful.

Spatial disorder effects of other device properties, such as absorber doping, $N$, carrier lifetime, $\tau$, and band gap, $E_g$, can be included by using the appropriate $j_0$ relation. For example, common diode relations include \cite{szePhysicsSemiconductorDevices2006}, 
\begin{subequations}\label{eq:relations}
\begin{align}
    j_0 &\propto N^{-1/2}\hspace{0.5em}\text{or}\hspace{0.6em}N^{-1}\\ 
    j_0 &\propto \tau^{-1/2} \hspace{0.8em}\text{or}\hspace{0.6em}\tau^{-1}\\
    j_0 &\propto\exp{\left(-E_g/(AkT)\right)}\label{eq:relations-c}.
\end{align}
\end{subequations}
The exponents in Eq. (\ref{eq:relations}) correspond to recombination in the depletion region (where $A=2$) or the quasi-neutral region (where $A=1$). In what follows, we will assume depletion region recombination with $j_0 \propto N^{-1/2}$ and $\tau^{-1}$. Substituting the general power-law relation, $j_0\propto x^{-m}$ (e.g., with $x=N$ or $x=\tau$) into Eq. (\ref{eq:vocloss}) leads to,
\begin{equation}
    \Delta V_{oc}=mAV_T\ln{\left(\frac{x_{geo}}{x_{eff}}\right)},
    \label{eq:xgeo}
\end{equation}
where the effective value is $x_{eff}=\langle x^{-m}\rangle^{-1/m}$ and $x_{geo}$ is the geometric mean of the parameter in question. The effective value determines the terminal voltage and $x_{geo}$ defines the value that serves as the loss reference (i.e., the zero-disorder, uniform case). With variable $x$ and $j_0\propto x^{-m}$, $V_{oc}\propto mAV_T\ln{x}$ and the standard deviation goes as $\sigma_{V_{oc}}=mAV_T\sigma_{ln{x}}$, where $\sigma_{\ln{x}}$ is the standard deviation of the distribution of $\ln{x}$. The disorder parameter in Eq.(\ref{eq:theta}) then becomes $\theta=\lvert m\rvert\sigma_{\ln{x}}$. The expansion in Eq. (\ref{eq:expansion}) holds with all moments related to the distribution of $\ln{x}$. Thus, the distribution of $\ln{N}$ or $\ln{\tau}$ determines the disorder effects.

For the case of band gap fluctuation, Eqs. (\ref{eq:Deltavoc}) and (\ref{eq:relations-c}) lead to $\Delta V_{oc}$ determined by $AV_T\ln{\langle\exp{\left(-E_g/AkT\right)}\rangle} -\langle E_g\rangle/e$. For a Gaussian band gap distribution, the area average of the exponential is,
\begin{equation}
    \left\langle\exp{\left(\frac{-E_g}{AkT}\right)}\right\rangle=\exp{\left(\frac{-\langle E_g\rangle}{AkT}+\frac{\sigma_{Eg}^2}{2(AkT)^2} \right)},
    \label{eq:normal}
\end{equation}
where $\sigma_{Eg}$ is the band gap standard deviation. That yields a loss of $\Delta V_{oc}=\sigma_{Eg}^2/(2AkTe)$, as reported in Ref. \cite{rauRadiativeEfficiencyLimits2004}. Note that Eq. (\ref{eq:normal}) contains the first two moments of the Gaussian distribution. Although higher order moments exist, all cumulants above second order vanish for the Gaussian. In that case, the expansion in Eq. (\ref{eq:expansion}) is exact when truncated after the second-order term.

This analysis enables the calculation of $V_{oc}$ loss for any distribution of local $V_{oc}$ or any parameter that pertains to it (within the equipotential approximation, $L\ll L_s$). For example, given a spatial map of $V_{oc}$, or other device properties, one can calculate the terminal $V_{oc}$ directly [second term in Eq. (\ref{eq:Deltavoc})] and quantify the disorder strength $\theta$. Measured distributions can also be input to the numerical simulations, which are not constrained by the analytical assumptions, allowing for nonuniformity of several properties simultaneously, correlations, and clustering.

\section{\label{sec:results}Results}

\begin{figure}[htb]
  \centering
  \includegraphics[width=0.97\columnwidth]{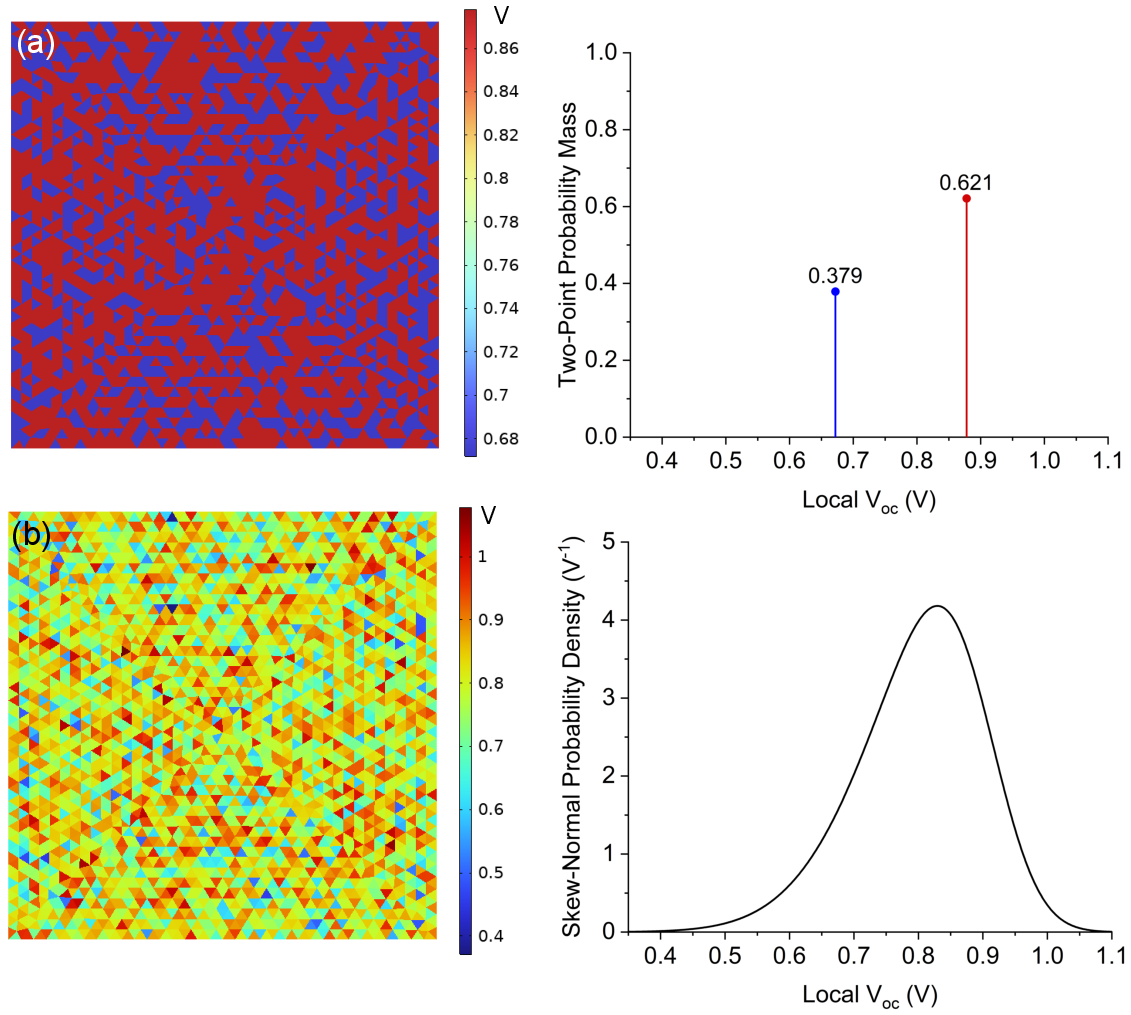}
  \caption{Spatial distributions of local diode $V_{oc}$ over a $100\times 100$ $\mathrm{\mu}$m$^2$ cell based on (a) two-point and (b) skew-normal, with corresponding probability distributions shown at right. Both distributions have the same mean (0.8 V), standard deviation (0.1 V), and skewness (-0.5), but differ in their higher-order statistics and low-voltage tails. The minimum/maximum values are (a) 0.672/0.878 V and (b) 0.371/1.08 V.}
  \label{fig:maps}
\end{figure}

To investigate the influence of nonuniformity and to validate the analytical results, we simulate $V_{oc}$ disorder using two different parametric distribution families, a continuous disorder family (Gaussian and skew-normal) and a discrete, two-state disorder family (two-point). In the two-point distribution, local $V_{oc}$ assumes either low or high values, $V_l$ or $V_h$, with probabilities $p$ and $1-p$, respectively. Mapping $V_{oc}$ onto a $100\times100$ $\mathrm{\mu}$m$^2$ cell by randomly selecting from the skew-normal and two-point distributions is shown in Fig. \ref{fig:maps}. The cell is comprised of approximately 3000 ``grains" represented by 3-micron triangular mesh elements. In both cases, $\langle V_{oc}\rangle=0.8$ V, standard deviation is 0.1 V, and the skewness is -0.5. For the two-point distribution, those same moments correspond to $V_l=0.672$ V, $V_h=0.878$ V, and $p=0.379$.  Although both distributions have the same first three moments, the skew-normal case spans a wider range from 0.371 V to 1.08 V. The lowest values are less likely to occur but have significant effects due to the exponential nature of the diode current-voltage characteristic. 

\begin{figure}[htb]
  \centering
  \includegraphics[width=0.9\columnwidth]{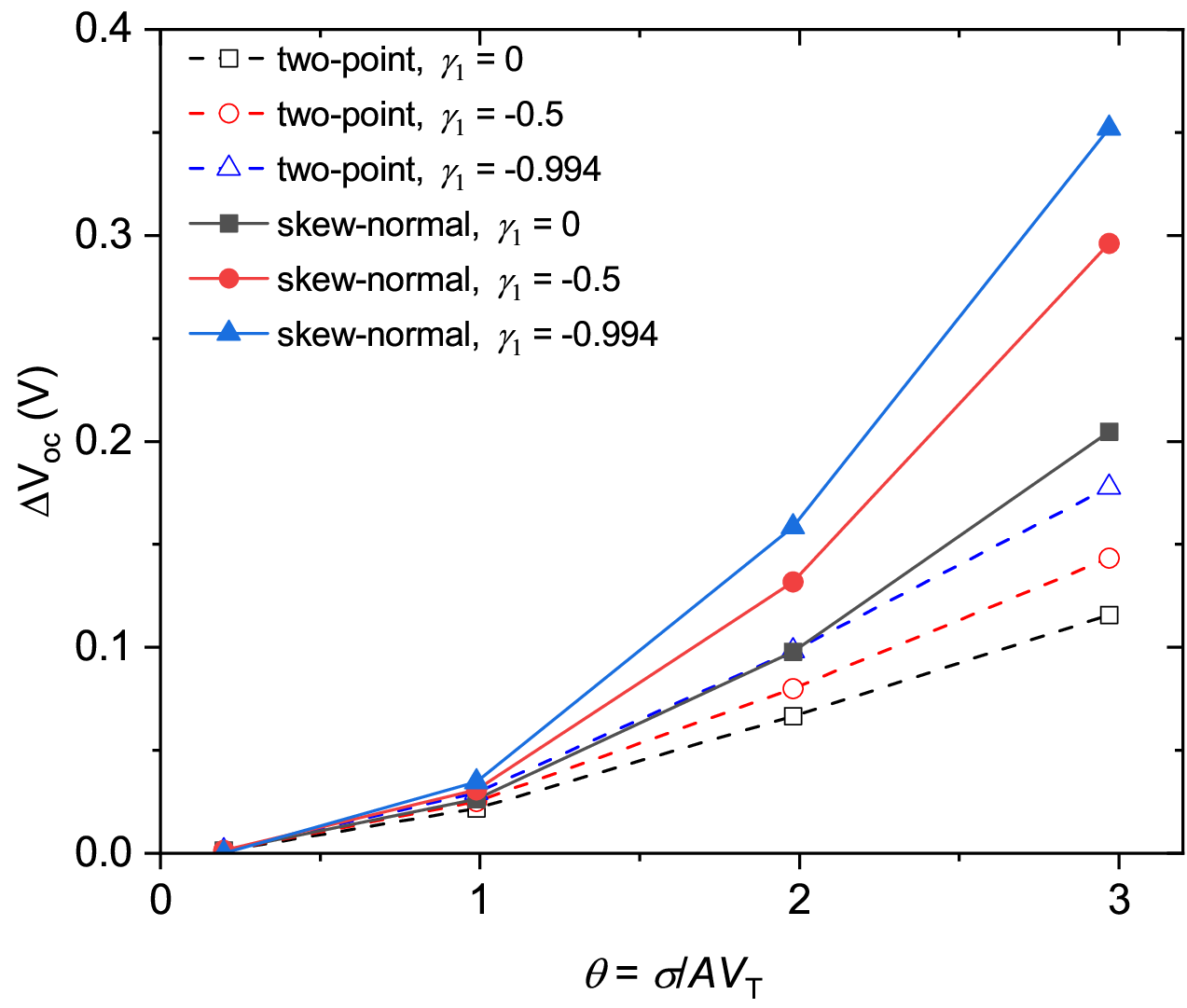}
  \caption{Simulations of $V_{oc}$ loss as a function of disorder parameter, $\theta$, with $A=2$ for two-point and skew-normal distributions with variable skewness shown, $\gamma_1$. Distributions with the same skewness have the same first three moments. As disorder increases, voltage loss depends on higher order moments than $\gamma_1$ and is quantified by Eq. (\ref{eq:Deltavoc}) for any distribution.}
  \label{fig:vocloss}
\end{figure}

Fig. \ref{fig:vocloss} shows numerical simulation of $V_{oc}$ loss as a function of $\theta$ for the same distributions as Fig. \ref{fig:maps} but with varying skewness. $\Delta V_{oc}$ is about the same for all distributions up to approximately $\theta=1$. In this example, $\theta\approx 1$ at room temperature when $\sigma=0.05$ V and $A=2$. For $\theta>1$, $V_{oc}$ loss increases as skewness becomes more negative and the skew-normal distribution is more detrimental to $V_{oc}$ due to the propensity of low $V_{oc}$ regions and their exponential tendency to draw in current. Thus, low-order statistics can adequately characterize weak disorder, but they cease to uniquely determine device performance as $\theta$ increases; the full distribution, particularly the low $V_{oc}$ tail, becomes more important.

\begin{figure}[htb]
  \centering
  \includegraphics[width=0.9\columnwidth]{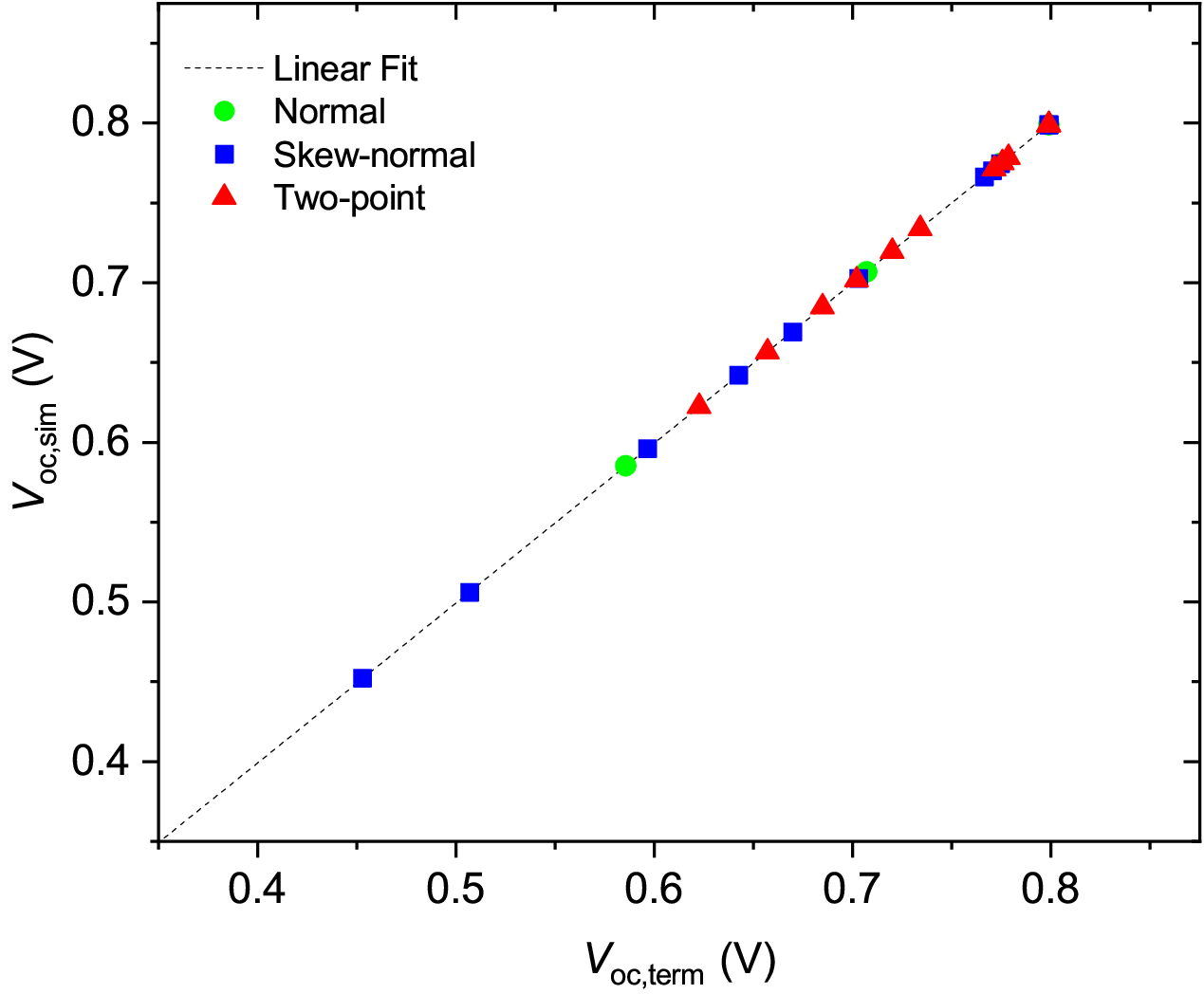}
  \caption{Numerically calculated device voltage ($V_{oc,sim}$) compared to the analytical result ($V_{oc,term}$) from Eq. (\ref{eq:Deltavoc}). Agreement for normal, skew-normal, and two-point distributions demonstrates the generality of Eq. (\ref{eq:Deltavoc}).}
  \label{fig:voclinear}
\end{figure}

The terminal $V_{oc}$ in Eq. (\ref{eq:Deltavoc}) is the logarithm of the moment generating function and therefore contains all moments of a given distribution. We computed the terminal voltage for the Gaussian, skew-normal, and two-point distributions with $\langle V_{oc}\rangle=0.8$ V, $\sigma=0.01,0.05,0.1,0.15$ V, and $\gamma_1=0,-0.5,-0.994$. Higher order moments than those specified exist but are not constrained to be equal across distribution families. The skewness value of $-0.994$ is close to the theoretical limit of approximately $\pm 0.995$ for a skew-normal distribution. We chose the skew-normal distribution because it provides a convenient way to vary skewness continuously while maintaining a relatively simple statistical description. Other distributions can exhibit greater skewness, but the analytical framework is not restricted to the skew-normal distribution.  Terminal voltage was calculated using both the second term in Eq. (\ref{eq:Deltavoc}), $V_{oc,term}$, and by FEM simulation, $V_{oc,sim}$, of the square cell model. Analytical values ($V_{oc,term}$) were calculated using the area-weighted distribution of local $V_{oc}$ assigned to the finite element mesh. The plot of $V_{oc,sim}$ versus $V_{oc,term}$ in Fig. \ref{fig:voclinear} shows excellent agreement between the analytical and simulation results for all three distributions. The linear fit has slope 1.0023 $\pm 0.00033$ and y-intercept $-0.00189$ $\pm 0.00023$ V. The small deviations from ideal agreement are likely associated with numerical approximations and finite lateral resistance in the simulated device. Close agreement across the distinct distribution classes validates the numerical framework against the exact analytical result of Eq. (\ref{eq:Deltavoc}).

\begin{figure}[htb]
  \centering
  \includegraphics[width=0.9\columnwidth]{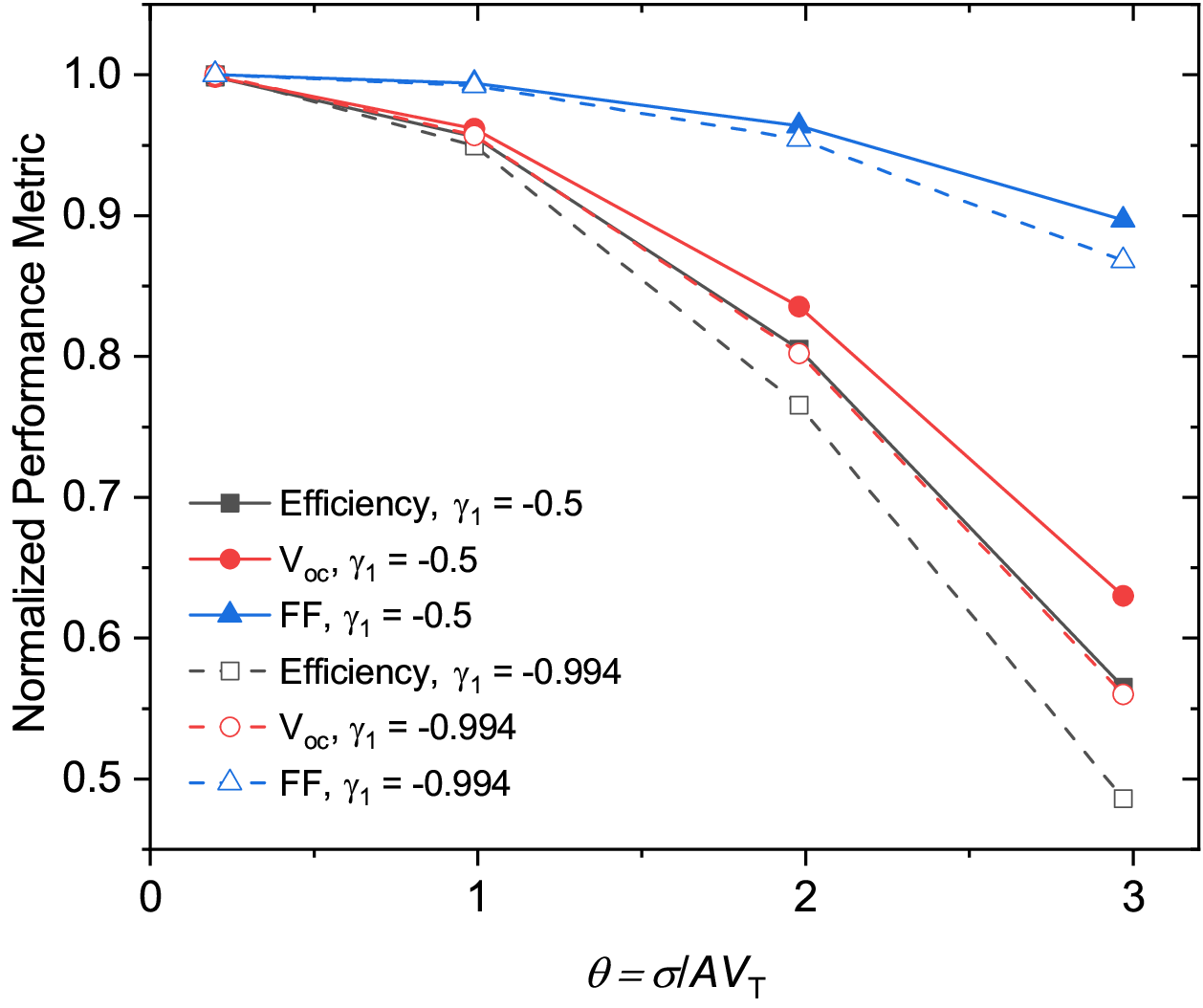}
  \caption{Simulated performance metrics (normalized to maxima) as functions of disorder parameter, $\theta$, with $A=2$ assuming a skew-normal distribution with skewness of $\gamma_1=$ -0.5 (solid) and -0.994 (dashed). $V_{oc}$ loss translates to fill factor loss as well.}
  \label{fig:metrics}
\end{figure}

Simulations of performance metrics as functions of disorder are shown in Fig. \ref{fig:metrics} assuming a skew-normal $V_{oc}$ distribution with $\langle V_{oc}\rangle=0.8$ V, $\sigma=0.01,0.05,0.1,0.15$ V, and $\gamma_1=-0.5$ and $-0.994$. Similar to Fig. \ref{fig:vocloss}, voltage loss increases as skewness becomes more negative. A slight decline in fill factor accompanies $V_{oc}$ loss, as expected \cite{greenSolarCellFill1981} (short-circuit current, $J_{sc}$, was assumed constant). Overall, $\theta\gtrsim 1$ results in significant efficiency loss.

\begin{figure}[htb]
  \centering
  \includegraphics[width=0.9\columnwidth]{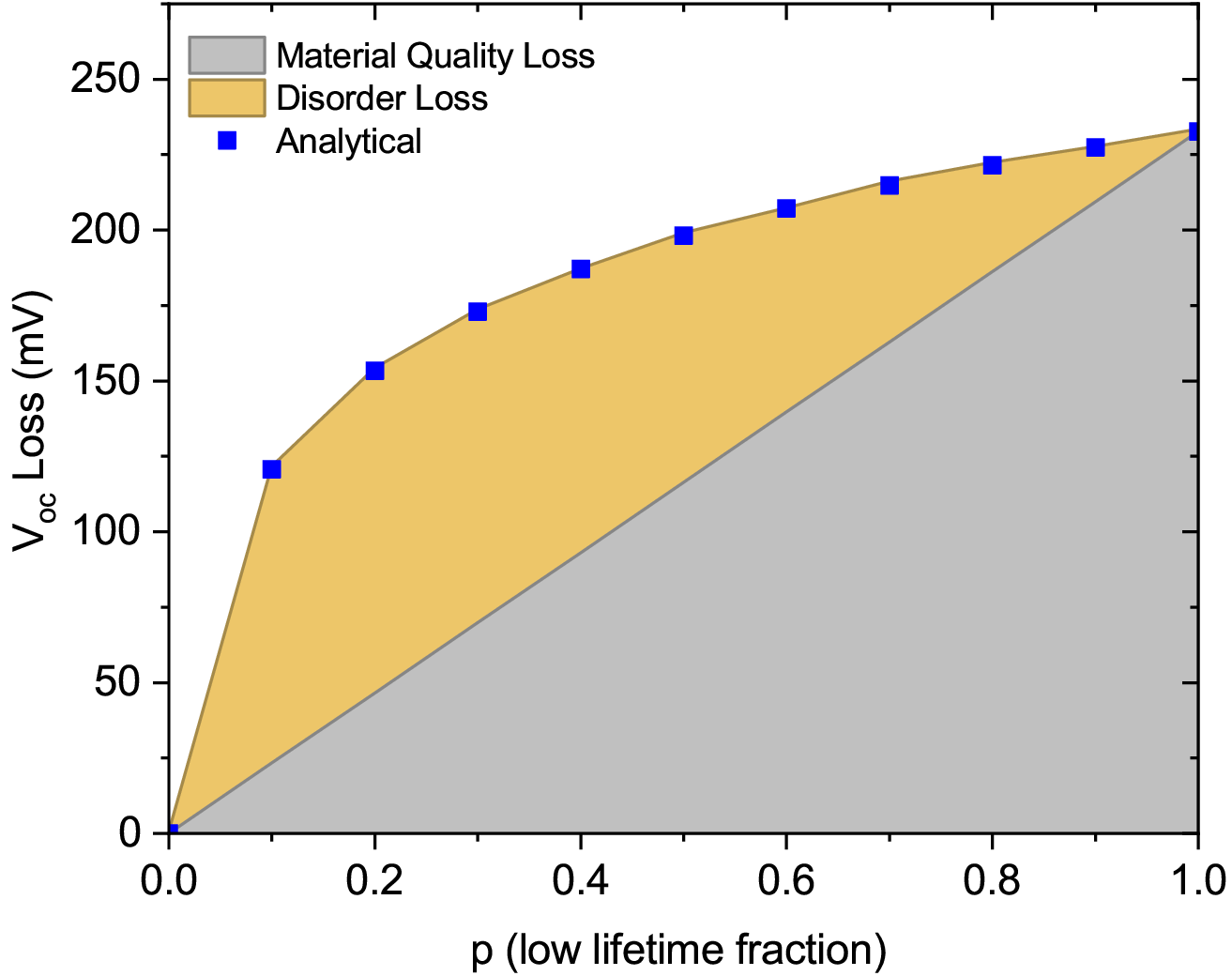}
  \caption{Total $V_{oc}$ loss decomposition into material- and disorder-induced effects. Simulations used a two-point distribution of minority carrier lifetimes with low and high values of 1 and 100 ns. Total $V_{oc}$ loss is relative to the uniform high-lifetime (100 ns) value of $V_{oc,h}=1.026$ V. Square points indicate the analytical result of Eq. (\ref{eq:tauloss2}).}
  \label{fig:voc_vs_p}
\end{figure}

An underlying cause of $V_{oc}$ nonuniformity may be spatial fluctuations in minority carrier lifetime. Consider a two-state lifetime system, possibly due to random grains having particularly defective grain boundaries. For example, we assume low and high lifetime grains of $\tau_{l}=1$ ns and $\tau_{h}=100$ ns, respectively, with probability, $p$, of finding $\tau_{l}$. Simulations indicate that when lifetime is spatially uniform at $\tau_{l}=1$ ns or $\tau_{h}=100$ ns, the open-circuit voltages attain low and high values of $V_{oc,l}=0.793$ V and $V_{oc,h}=1.026$ V, respectively. Fig. \ref{fig:voc_vs_p} shows that the total voltage loss relative to $V_{oc,h}$ can be separated into two contributions: a material-quality loss, $p(V_{oc,h}-V_{oc,l})$, associated with the increasing fraction of low-lifetime regions, and an additional disorder-induced loss, $\Delta V_{oc}$, arising from the nonlinear averaging of local diode currents. The material-quality contribution increases linearly with the low-lifetime fraction, whereas the disorder penalty reaches a maximum at an intermediate fraction and vanishes when the device becomes uniform. Thus, a relatively small fraction of defective material can produce a disproportionately large reduction in terminal voltage, even when most of the device retains a high minority-carrier lifetime. For specificity, the material quality loss at $p=0.2$ is 47 mV while the disorder-induced penalty is 107 mV. The result is a total loss of 154 mV, even though 80\% of the cell has a lifetime of 100 ns. Simulations indicate that an effective lifetime of $\tau_{eff}=4.8$ ns would be required to obtain the same $V_{oc}$ as the $p=0.2$ case using a 1D model. 

With the above lifetime distribution in mind, the analytical prediction for $\Delta V_{oc}$ can be calculated with Eq. (\ref{eq:vocloss}) and its specification to Eq. (\ref{eq:xgeo}). In our simulations, $j_0\propto\tau^{-1}$ ($m=1)$ for depletion region recombination yielding,
\begin{equation}
    \Delta V_{oc}=AV_T\left[\ln{\left\langle\frac{1}{\tau}\right\rangle+\langle\ln\tau\rangle}  \right].
    \label{eq:tauloss}
\end{equation}
For the two-point distribution this can be expressed as,
\begin{equation}
    \Delta V_{oc}=AV_T\ln{\left[\left(\frac{p}{\tau_{l}}+\frac{1-p}{\tau_{h}}\right)\tau_{l}^p\tau_{h}^{(1-p)} \right]}.
    \label{eq:tauloss2}
\end{equation}
As shown in Fig. \ref{fig:voc_vs_p}, the analytical result (square points) matches the simulations. The maximum disorder-induced loss occurs at $p_{max}=[\ln{(\tau_h/\tau_l)}]^{-1}-[(\tau_h/\tau_l)-1]^{-1}$, and depends only on the high to low lifetime ratio.

An equivalent interpretation defines the effective lifetime $\tau_{eff}=\langle1/\tau\rangle^{-1}=\tau_{har}$ (harmonic mean when $m=1$) and a geometric mean $\ln({\tau_{geo}})=\langle\ln{\tau} \rangle$, such that,
\begin{equation}
    \Delta V_{oc}=AV_T\ln{\frac{\tau_{geo}}{\tau_{har}}},
    \label{eq:tauloss3}
\end{equation}
in accordance with Eq. (\ref{eq:xgeo}). Since $\tau_{geo}\geq\tau_{har}$, it is always the case that $\Delta V_{oc}\geq 0$. Using values from the numerical example in Fig. \ref{fig:voc_vs_p}, with $p=0.2$, $\tau_{low}=1$ ns, and $\tau_{high}=100$ ns, yields $\tau_{geo}=40$ ns and $\tau_{har}=4.8$ ns (consistent with the simulation results, cf. Fig \ref{fig:voc_vs_p}). Recent work stated the important role of $\tau_{har}$ on the interpretation of spatial time resolved photoluminescence measurements in the presence of lateral minority carrier lifetime inhomogeneity \cite{rosenblattEffectsInhomogeneousCarrier2026}. 

\begin{figure}[htb]
 \centering
  \includegraphics[width=0.9\columnwidth,clip]{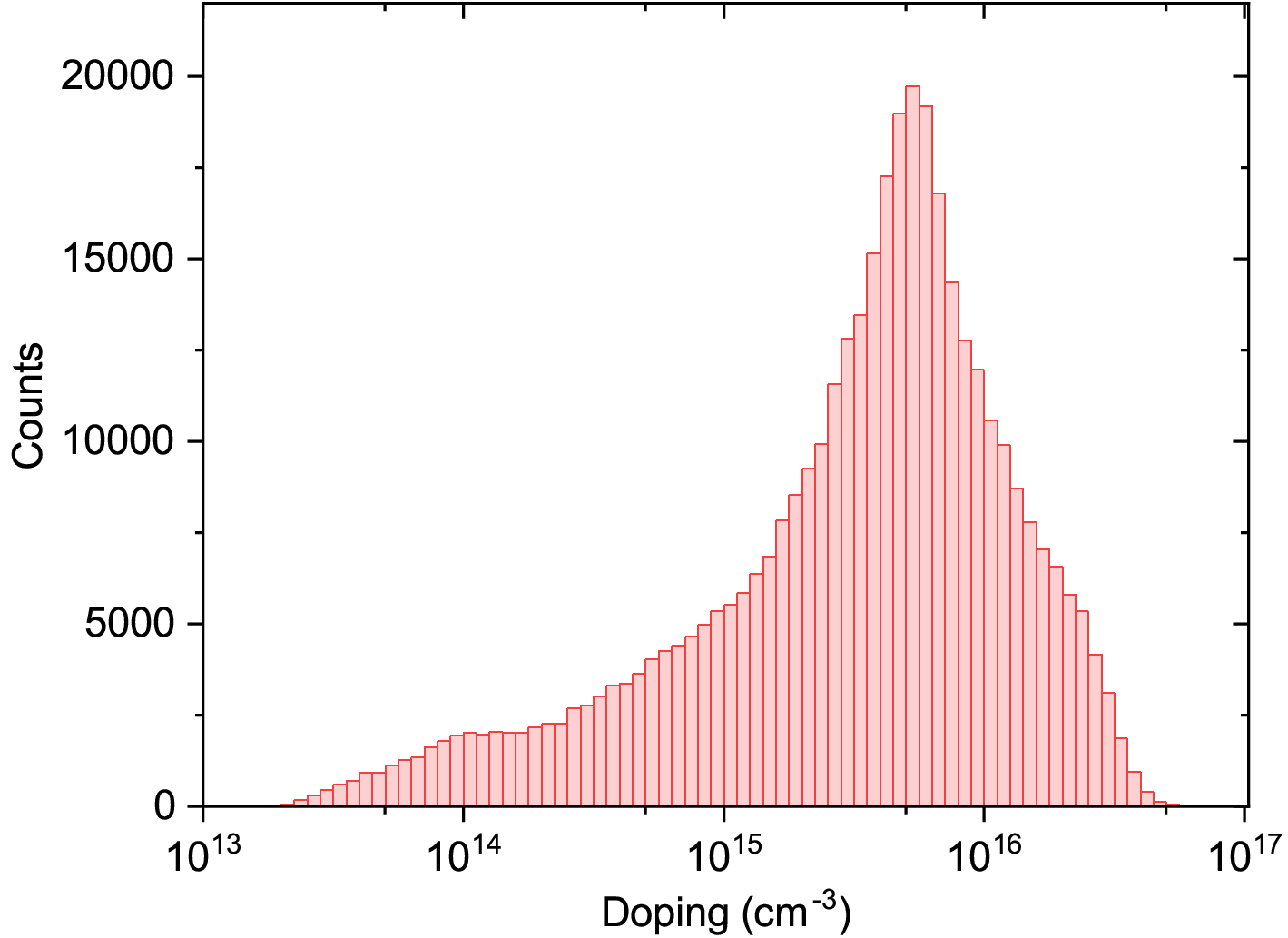}
  \caption{Measured doping distribution from a phosphorus-doped Cd(Se,Te) device inferred from scanning spreading resistance microscopy \cite{jiangMicroelectronicStructureDoping2025}.}
  \label{fig:histogram}
\end{figure}

Next we analyze experimental data for doping distribution in a phosphorus-doped Cd(Se,Te) device \cite{jiangMicroelectronicStructureDoping2025}. Scanning spreading resistance microscopy (SSRM) was used to infer doping maps over several $15\times15$ $\mathrm{\mu}$m$^2$ areas. The observed spatial fluctuations in doping can alter the depletion width and built-in potential of the local p-n junctions. Fig. \ref{fig:histogram} shows the doping distribution with data combined from several scan areas. The distribution has arithmetic mean $\bar{N}=6.1\times 10^{15}$ cm$^{-3}$, geometric mean $N_{geo}=3.0\times 10^{15}$ cm$^{-3}$, and $N_{eff}=1.6\times 10^{15}$ cm$^{-3}$ with significant left skewness down to almost 10$^{13}$ cm$^{-3}$. From Eq. (\ref{eq:xgeo}) with $x=N$ and assuming $j_0\propto N^{-1/2}$ ($m=1/2$), we obtain $\theta=0.72$ and $\Delta V_{oc}=16.3$ mV (assuming $A=2$ and $T=293.15$ K). Notably, the arithmetic mean doping does not define the appropriate uniform reference device; the reference is set by the geometric mean of the quantity controlling $j_0$. Running the numerical simulation by randomly projecting doping values selected from the distribution in Fig. \ref{fig:histogram} onto the cell model yielded $\Delta V_{oc}=15.9$ mV. The numerically calculated absolute efficiency loss was 0.48\%.

\section{\label{sec:disc}Discussion}

Different physical manifestations of disorder can produce macroscopic performance losses governed by the same statistical framework, even when their microscopic origins are unrelated. For example, Gaussian energetic disorder leads to the familiar $\sigma_E^2/(2kT)$ energy shift in descriptions of charge-transfer-state disorder in organic photovoltaics \cite{khanInfluenceDisorderState2021a}, band-gap fluctuations \cite{rauRadiativeEfficiencyLimits2004}, and electrostatic potential fluctuations \cite{moseleyImpactDopantinducedOptoelectronic2020}. These expressions correspond to the second-cumulant contribution of Eq. (\ref{eq:expansion}). For Gaussian distributions, all higher cumulants vanish, making the variance expression exact. More generally, however, disorder need not be Gaussian, and its macroscopic consequences can depend strongly on skewness, higher-order cumulants, and distribution tails. The CGF framework developed here provides a unified description of these effects without requiring the underlying disorder mechanisms to share a common physical origin.

A given statistical distribution can have different physical consequences depending on certain characteristic lengths. The electrode equipotential assumption applies when the device length scale is smaller than electrode screening length, $L\ll L_s$. This condition is commonly approached by cell and module designs intended to minimize lateral resistive voltage losses. In this regime, the spatial arrangement of local diode properties is irrelevant if their area-weighted distribution is unchanged, because every local diode experiences essentially the same voltage. As $L$ approaches or exceeds $L_s$, lateral voltage gradients develop and the spatial organization of disorder can influence the device response. Within the equipotential regime, however, the statistical cost of a specified distribution of local diode properties has the universal form governed by the CGF.

The present theory is based on parallel micro-diode elements. Therefore, the relevant spatial scale is the scale over which a local diode current-voltage relation can be meaningfully assigned. If a spatially resolved measurement directly provides a local diode property, such as $V_{oc}$ or $j_0$, its statistical distribution can be used directly in the analytical framework, provided the measurement resolves this scale. For measurements of an underlying material property, such as doping, lifetime, or band gap, an additional physical relation is required to map the measured quantity onto the corresponding local diode response. This mapping need not occur at the spatial resolution of the measurement. Carrier transport, electrostatic coupling, and microstructural features such as grain boundaries can cause material variations over smaller length scales to collectively determine the response of a larger region. Thus, the theory does not prescribe the microscopic mapping from material disorder to local diode properties; rather, it determines the terminal response once a physically meaningful spatial distribution of local diode properties has been established.

The experimental doping example demonstrates application of the framework when a physical mapping between a measured material property and the local diode response is assumed. Here, the measured doping distribution was mapped onto the local recombination current using $j_0\propto N^{-1/2}$. This treatment assumes that the measured doping variations are reflected in the local diode response at the spatial scale represented in the model. In a polycrystalline device, however, carrier transport and grain-boundary recombination can couple material properties over larger regions, so a high-resolution doping measurement need not correspond point-by-point to local $j_0$. The calculated $\Delta V_{oc}$ should therefore be interpreted as the disorder penalty associated with the measured doping distribution under the assumed local mapping, rather than as a complete microscopic prediction for the particular device. The spatial extent of data collection should also be considered. Statistical significance requires that spatially resolved measurements go beyond the mean and standard deviation and collect sufficient data to capture the rare but important tail states.

For simplicity in the analysis, $j_{ph}$ and $A$ were assumed to be spatially uniform. In practice, $j_0$ can vary by orders of magnitude because of its strong dependence on local electronic properties, whereas $j_{ph}$ variations are generally expected to be more limited under nearly uniform illumination. Spatial variations in $A(\mathbf{r})$ are more complex because it appears within the exponential and cannot be separated from the local diode response. The numerical framework can account for simultaneous spatial variations in $j_0$, $j_{ph}$, $A$, and other measurable device parameters, including correlations among them. These effects are left for future work.

\section{\label{sec:conc}Conclusions}

The macroscopic response of electrically coupled, exponentially responding elements can differ fundamentally from the average response of their individual components. For photovoltaic devices, we have shown that lateral variations in saturation current produce an intrinsic voltage penalty governed exactly, in the equipotential regime, by the cumulant generating function of the local open-circuit voltage distribution. This provides a general statistical description that extends conventional Gaussian and variance-based treatments to arbitrary distributions and connects disorder arising from different physical mechanisms through a common framework.

The dimensionless disorder strength, $\theta=\sigma/(AV_T)$, provides a practical measure of this effect. For $\theta\ll 1$, the voltage penalty is dominated by variance, whereas for $\theta\gtrsim 1$, higher-order statistics and low-voltage tails become increasingly important. By relating variations in carrier lifetime, doping, and band gap to the local saturation current, the framework enables spatially resolved measurements to be translated into device-level voltage and efficiency losses, providing a basis for evaluating strategies to mitigate disorder-induced performance losses.

\begin{acknowledgments}
The authors thank Chun-Sheng Jiang of NLR for useful discussions. This work was authored in part by the National Laboratory of the Rockies for the U.S. Department of Energy (DOE), operated under Contract No. DE-AC36-08GO28308. Funding provided by U.S. DOE Office of Critical Minerals and Energy Innovation Integrated Energy Systems Office under project number 52778. The views expressed in the article do not necessarily represent the views of the DOE or the U.S. Government. The U.S. Government retains and the publisher, by accepting the article for publication, acknowledges that the U.S. Government retains a nonexclusive, paid-up, irrevocable, worldwide license to publish or reproduce the published form of this work, or allow others to do so, for U.S. Government purposes.
\end{acknowledgments}

\bibliography{PV_nonuniformity}

\end{document}